\documentclass[11pt,a4paper]{article}

\usepackage{iftex}
\ifPDFTeX
  \usepackage[T1]{fontenc}
  \usepackage{lmodern}
\else
  \usepackage{fontspec}
\fi
\usepackage[textwidth=146mm,textheight=232mm,centering]{geometry}
\usepackage{amsmath,amssymb,amsthm,mathtools}
\usepackage{microtype}
\usepackage{enumitem}
\usepackage{tikz}
\usepackage{xcolor}
\definecolor{refblue}{RGB}{0,66,170}
\usepackage{hyperref}
\hypersetup{
  colorlinks=true,
  citecolor=refblue,
  linkcolor=refblue,
  urlcolor=black,
  pdfauthor={Zhe Lin and Yiheng Wang},
  pdftitle={Context-Freeness of Lambek Grammars with Finite Atomic Assumptions},
  pdfsubject={Categorial grammars, interpolation and derivability},
  pdfkeywords={Lambek calculus, atomic assumptions, context-free grammars, brackets}
}

\newtheorem{theorem}{Theorem}
\newtheorem{lemma}[theorem]{Lemma}
\newtheorem{corollary}[theorem]{Corollary}
\theoremstyle{definition}
\newtheorem{definition}[theorem]{Definition}
\newtheorem{example}[theorem]{Example}

\newcommand{\LC}{\mathbf{L}}
\newcommand{\LB}{\mathbf{L}^{\Diamond}}
\newcommand{\rulesys}{\mathcal{R}_{\Psi}}
\newcommand{\At}{\mathsf{At}}
\newcommand{\seq}{\Rightarrow}
\newcommand{\ldiv}{\mathbin{\backslash}}
\newcommand{\dia}{\Diamond}
\newcommand{\bx}{\blacksquare}
\newcommand{\br}[1]{\langle #1\rangle}
\newcommand{\size}[1]{\lVert #1\rVert}
\newcommand{\yield}{\operatorname{yd}}
\newcommand{\lang}{\mathcal{L}}
\newcommand{\Gr}{\mathcal{G}}
\newcommand{\CFG}{\mathcal{C}}
\newcommand{\nt}[1]{[#1]}
\newcommand{\step}[3]{\frac{#1}{#2}\,{\scriptstyle (#3)}}
\newcommand{\hypone}{\mathrm{H}_1}
\newcommand{\hyptwo}{\mathrm{H}_2}
\newcommand{\cutrule}{\mathrm{Cut}}
\newcommand{\NP}{\mathsf{NP}}
\newcommand{\proofcase}[1]{\par\smallskip\noindent\emph{#1}\enspace\ignorespaces}

\setlist[enumerate]{leftmargin=*,itemsep=2pt,topsep=4pt}
\makeatletter
\renewcommand{\@maketitle}{
  \begin{center}
    {\LARGE\bfseries \@title\par}
    \vspace{0.75em}
    {\large \@author\par}
  \end{center}
}
\makeatother

\title{Context-Freeness of Lambek Grammars\\[3pt]
  with Finite Atomic Assumptions}
\author{Zhe Lin\thanks{Department of Philosophy, Xiamen University,
    Xiamen 361005, China.
    \newline
    \href{mailto:pennyshaq@163.com}{\quad \quad\nolinkurl{pennyshaq@163.com}}}
  \quad and \quad
  Yiheng Wang\thanks{Department of Philosophy, Institute of Logic and
    Cognition, Sun Yat-sen University, Guangzhou 510275, China.
    \newline
    \href{mailto:ianwang747@gmail.com}{\quad \quad\nolinkurl{ianwang747@gmail.com}}}}
\date{}

\begin{document}
\maketitle

\begin{abstract}
We prove that finitely many atomic assumptions
\({p_1,\ldots,p_k\seq q}\), \(k\geq1\), preserve the context-freeness
of Lambek grammars, answering a question of Buszkowski. We allow
recursive assumptions and also treat the calculus with brackets.
To each cut-free derivation we assign a chordal graph. The distance
between the endpoints of an antecedent fragment bounds the size of
an interpolant for that fragment. This bound yields a binary reduction
lemma and an effective translation into context-free grammars.
Derivability in either calculus is \(\NP\)-complete, whether the
assumptions are part of the input or fixed in advance.
\end{abstract}

\section{Introduction}\label{sec:intro}

Pentus \cite{Pentus1993,Pentus1997} proved that every Lambek
grammar generates a context-free language. Buszkowski
\cite[\S4, after Theorem~4.3]{Buszkowski2010} asked whether this
remains true if we add finitely many assumptions of the form
\begin{equation}\label{eq:atomic}
             p_1,\ldots,p_k\seq q
             \qquad(k\geq 1)
\end{equation}
where all the types are atomic. Read backwards, each assumption
looks like a context-free production \(q\to p_1\cdots p_k\).
How does it interact with product and the two divisions?

The single assumption \(p,q\seq p\) already has infinite closure
under cut. Cutting it against itself gives \(p,q,q\seq p\), and
further cuts give \(p,q^j\seq p\) for every \(j\geq1\), where \(q^j\)
is a list of \(j\) copies of \(q\). Right division can discharge
these copies one by one, yielding \(p\seq p/q\), \(p\seq (p/q)/q\),
and so on.

Let \(\Phi\) be a finite set of sequents \eqref{eq:atomic}, reusable
without substitution for their atoms. The \(p_i\) may repeat and
any of them may equal \(q\). Write \(\LC(\Phi)\) for the associative
Lambek calculus \cite{Lambek1958} with these assumptions and
\(\LB(\Phi)\) for its extension with brackets. Both require nonempty
antecedents. In \(\LB(\Phi)\) we accept a word if some bracketing
of its lexical types derives the goal.

\begin{theorem}[Context-freeness]\label{thm:grammar}
Every grammar based on \(\LC(\Phi)\) or \(\LB(\Phi)\) can be
effectively converted into an equivalent context-free grammar.
For each fixed finite \(\Phi\), the languages generated by grammars
of either kind are exactly the context-free languages that omit the
empty word.
\end{theorem}

\begin{theorem}[Derivability]\label{thm:NP}
Derivability in \(\LC(\Phi)\) and in \(\LB(\Phi)\) is
\(\NP\)-complete when the input consists of \(\Phi\) and a sequent.
It remains \(\NP\)-complete for every fixed finite \(\Phi\).
\end{theorem}

For unary assumptions \(p\seq q\), Buli\'nska \cite{Bulinska2005}
proved context-freeness by adapting Pentus's binary reduction lemma.
Foret \cite{Foret2014} showed how to simulate a preorder on atomic
types in the ordinary calculus while preserving the number of types
assigned to each word. The distinction between antecedent and
succedent in \eqref{eq:atomic} is essential. The assumptions
\(p,q\seq r\) and \(p\cdot q\seq r\) are interderivable, by product
left in one direction and a cut with \(p,q\seq p\cdot q\) in the
other. If we also admit assumptions \(r\seq p\cdot q\), the grammars can
generate every recursively enumerable language omitting the empty
word \cite[Theorem~3]{Buszkowski2005}.

For Moortgat's calculus with brackets \cite{Moortgat1996}, Kanazawa
\cite{Kanazawa2018} proved context-freeness by combining Pentus's
method with a lemma of J\"ager \cite{Jager2003} on the decomposition
of bracketed antecedents. Zhe Lin and Xinshu Wang
\cite[Sections~3 and~4]{LinWang2023} studied the same calculus with
assumptions \eqref{eq:atomic}, which they call \emph{primary
assumptions}. Their argument for context-freeness imposes a
transitivity condition on \(\Phi\) that includes closure under cut.
It expands positive occurrences of atoms into products. In the
example above, iterating this expansion gives \(p\), \(p\cdot q\),
\((p\cdot q)\cdot q\), and so on. Hence one cannot obtain a finite
lexicon simply by listing all the expansions. Lin and Wang asked
whether a non-context-free language might be generated in the absence
of transitivity. Theorem~\ref{thm:grammar} answers this question in
the negative.

The difficulty in applying Pentus's proof directly is already visible
in \(p,q\seq p\). In the free group on the atoms, the product of the
values of the antecedent types of a provable Lambek sequent equals
the value of its succedent. Our assumption would force the generator
for \(q\) to be the identity, so the reduced group word would lose
all occurrences of \(q\). We measure distances between positions in
a proof instead. At a binary atomic inference we join the two premise
graphs at a vertex and add an edge between their outer endpoints.
For a fragment crossing the join, a shortest path may use this edge.
We then interpolate the material on either side of the fragment and
use the divisions to obtain a type for the fragment itself.

For \(\Phi=\{p,q\seq p\}\), a proof of \(p,q,q\seq p\) already
requires cut if the assumption is taken as an initial sequent.
Section~\ref{sec:rules} gives an equivalent cut-free calculus.
Counting its inferences gives a polynomial bound on proof size
(Section~\ref{sec:complexity}). The lower bound in Theorem~\ref{thm:NP}
comes from Pentus's result for the ordinary calculus \cite{Pentus2006}.
In Section~\ref{sec:distance} we use the cut-free calculus to prove
the interpolation bound. Section~\ref{sec:grammar} uses it to reduce
adjacent types in a flat antecedent. A separate decomposition removes
structural brackets one pair at a time. The resulting grammar gives
cubic-time recognition for a fixed lexicon, goal and set of assumptions.

\section{The calculi and their atomic rules}\label{sec:rules}

\subsection{Sequents and grammars}

Let \(\At\) be a countably infinite set of atoms, written \(p,q,r,\ldots\).
The types and antecedent structures of the calculus with brackets are
given by
\[
\begin{aligned}
 A,B &::= p \mid A\cdot B \mid A\ldiv B \mid B/A \mid \dia A \mid \bx A,\\
 \Gamma,\Delta &::= A \mid (\Gamma,\Delta) \mid \br{\Gamma}.
\end{aligned}
\]
We take the comma to be associative. Thus a structure is a nonempty
list of items, each of which is a type or a bracketed structure.
A pair of brackets delimits a list of its own. For example,
\(A,\br{B,C}\) and \(\br{A,B},C\) are different structures.
We use \(\br{\Gamma}\) for the structural operation written
\(\circ\Gamma\) in \cite{LinWang2023}, and \(\bx\) for the right adjoint
of \(\dia\), also written \(\Box^\downarrow\) in the literature on
brackets \cite{Kanazawa2018}. A \emph{flat} structure is a list
of types. Its types may contain modalities.

A sequent is an expression \(\Gamma\seq A\). A context \(K[-]\)
is a structure with one distinguished hole, possibly at an inner
level. The hole may also constitute the whole context. In \(K[\Delta]\)
the list \(\Delta\) replaces the hole at its own level. In decompositions
of lists we allow a prefix or a suffix to be empty. Every antecedent
and every list enclosed in brackets must be nonempty.

The initial sequents of \(\LB(\Phi)\) are \(A\seq A\) and the
members of \(\Phi\). Its rules are cut,
\[
  \step{\Pi\seq A\qquad K[A]\seq C}{K[\Pi]\seq C}{\cutrule}
\]
the product and division rules,
\[
\begin{array}{@{}c@{\qquad\quad}c@{}}
 \displaystyle\step{K[A,B]\seq C}{K[A\cdot B]\seq C}{\cdot L}
 &
 \displaystyle\step{\Gamma\seq A\qquad\Delta\seq B}
                  {\Gamma,\Delta\seq A\cdot B}{\cdot R}
 \\[14pt]
 \displaystyle\step{\Pi\seq A\qquad K[B]\seq C}
                  {K[\Pi,A\ldiv B]\seq C}{\backslash L}
 &
 \displaystyle\step{A,\Gamma\seq B}{\Gamma\seq A\ldiv B}{\backslash R}
 \\[14pt]
 \displaystyle\step{\Pi\seq A\qquad K[B]\seq C}
                  {K[B/A,\Pi]\seq C}{/L}
 &
 \displaystyle\step{\Gamma,A\seq B}{\Gamma\seq B/A}{/R}
\end{array}
\]
and the four rules for the modalities
\[
\begin{array}{@{}c@{\qquad\quad}c@{}}
 \displaystyle\step{K[\br{A}]\seq C}{K[\dia A]\seq C}{\dia L}
 &
 \displaystyle\step{\Gamma\seq A}{\br{\Gamma}\seq\dia A}{\dia R}
 \\[14pt]
 \displaystyle\step{K[A]\seq C}{K[\br{\bx A}]\seq C}{\bx L}
 &
 \displaystyle\step{\br{\Gamma}\seq A}{\Gamma\seq\bx A}{\bx R}.
\end{array}
\]
For \(\LC(\Phi)\) omit the modalities, the structural brackets and
their rules. We write \(\vdash_\Phi\Gamma\seq A\) when the choice of
calculus is clear.

\begin{definition}\label{def:grammar}
A \emph{type grammar} is a triple \(\Gr=(\Sigma,I,S)\), where
\(\Sigma\) is a finite alphabet, \(I\) assigns to each \(a\in\Sigma\)
a finite set of types, and \(S\) is a distinguished type.
The yield \(\yield(\Gamma)\) is the list of types obtained by erasing
all structural brackets. The language \(\lang_\Phi(\Gr)\) consists
of those \(a_1\cdots a_n\in\Sigma^+\) for which there are types
\(A_i\in I(a_i)\) and a structure \(\Gamma\) such that
\[
    \yield(\Gamma)=A_1,\ldots,A_n
    \qquad\text{and}\qquad
    \vdash_\Phi\Gamma\seq S .
\]
In the ordinary calculus the only possible \(\Gamma\) is the list
\(A_1,\ldots,A_n\) itself.
\end{definition}

\subsection{From initial sequents to rules}

An assumption used as an initial sequent may be cut against another
copy of itself. For \(\Phi=\{p,q\seq p\}\) this gives
\begin{equation}\label{eq:selfcut}
     \step{p,q\seq p\qquad p,q\seq p}{p,q,q\seq p}{\cutrule}.
\end{equation}
The conclusion is not initial, and no logical rule has a conclusion
consisting entirely of atoms. Thus \eqref{eq:selfcut} has no cut-free
counterpart in this presentation. The proof of
\cite[Theorem~2.4]{LinWang2023} treats cuts between an assumption
and a logical inference. A cut with two assumption leaves requires
a separate argument, since transitivity is expressly set aside in
\cite[Remark~2.6]{LinWang2023}. We shall give the exact condition
under which cut is admissible in this presentation. For general
\(\Phi\) we turn the assumptions into inference rules.

\begin{lemma}[Binarization]\label{lem:binary}
From \(\Phi\) one can construct a finite set \(\Psi\) of unary and
binary atomic assumptions, of linear total length in atom occurrences,
such that a sequent containing none of the new atoms is derivable
from \(\Phi\) if and only if it is derivable from \(\Psi\).
\end{lemma}
\begin{proof}
Keep the assumptions of arity one or two. For each assumption
\eqref{eq:atomic} with \(k\geq3\) choose distinct fresh atoms
\(r_2,\ldots,r_{k-1}\) private to that assumption. Replace it by
\[
 p_1,p_2\seq r_2,\qquad
 r_{i-1},p_i\seq r_i\quad(3\leq i<k),\qquad
 r_{k-1},p_k\seq q .
\]
Successive cuts recover the original sequent. Conversely, interpret
\(r_i\) throughout a proof as the left-associated product
given by \(P_1=p_1\) and \(P_i=P_{i-1}\cdot p_i\). Each translated
assumption except the last follows by product right from identities.
The last, \(P_{k-1},p_k\seq q\), follows by product left from
\eqref{eq:atomic}. All logical inferences and cuts survive the
translation. The translation fixes the endsequent, and each long
assumption uses just \(k-2\) new atoms.
\end{proof}

Take the new atoms outside the sequent under consideration or,
when working with a grammar, outside its lexicon and goal. In the
calculus \(\rulesys\) the only initial sequents are the atomic
identities \(p\seq p\).
Keep the logical rules and replace the assumptions and cut by
\begin{equation}\label{eq:hrules}
\begin{array}{@{}c@{\qquad\qquad}c@{}}
 \displaystyle\step{\Gamma\seq p}{\Gamma\seq q}{\hypone}
 &
 \displaystyle\step{\Gamma\seq p\qquad \Delta\seq q}
                      {\Gamma,\Delta\seq r}{\hyptwo}\\[5pt]
 (p\seq q)\in\Psi & (p,q\seq r)\in\Psi .
\end{array}
\end{equation}
The rule \(\hyptwo\) has the form of the Buszkowski rule
\(\mathrm{(B1)}\) in Kanovich, Kuznetsov and Scedrov \cite{KKS2016},
here with both antecedents nonempty. We use \(\rulesys\) for either
choice of logical rules.

\begin{lemma}[Cut]\label{lem:cut}
If \(\Pi\seq F\) and \(K[F]\seq C\) have proofs in \(\rulesys\), then
so does \(K[\Pi]\seq C\).
\end{lemma}
\begin{proof}
Induct lexicographically on the number of connectives in \(F\) and
the sum of the heights of the two proofs. If either proof is an
atomic identity, the other proof suffices.

Suppose first that the indicated occurrence of \(F\) in the second
proof is not principal in the last inference. It has a unique
occurrence as an antecedent item in one premise. Apply the induction
hypothesis there and repeat the inference. For example, when the last
rule is \(\hyptwo\) and \(F\) belongs to the second premise, the step is
\[
 \step{\Gamma\seq p\qquad J[F]\seq q}{\Gamma,J[F]\seq r}{\hyptwo}
 \quad\longmapsto\quad
 \step{\Gamma\seq p\qquad J[\Pi]\seq q}{\Gamma,J[\Pi]\seq r}{\hyptwo}.
\]
The induction uses the shorter proof of \(J[F]\seq q\). The same
permutation works in the first premise and for \(\hypone\). In a
division-left rule the occurrence may also be in the argument
premise. For \((\dia R)\) the occurrence is inside the new brackets,
so we substitute in the premise and then restore the brackets.
Replacing one item by a nonempty list preserves all nonemptiness
conditions.

If \(F\) is principal on the right of the cut, it is compound.
This excludes both atomic rules as last inferences on the left.
If the first proof ends in a left rule, cut the premise carrying
the succedent \(F\) into \(K[F]\seq C\) first. Repeat the left rule
inside \(K[-]\), retaining the argument premise in the case of
a division. The height of the first proof used in the cut has
decreased.

It remains to reduce the principal cuts. In each of the following
reductions we use the induction hypothesis only on proper subformulas
of \(F\).
\begin{enumerate}[label=\textup{(\roman*)}]
\item For \(F=A\cdot B\), cut \(\Pi_1\seq A\) and \(\Pi_2\seq B\)
successively into \(K[A,B]\seq C\). This gives \(K[\Pi_1,\Pi_2]\seq C\).
\item For \(F=A\ldiv B\), cut \(\Delta\seq A\) into \(A,\Pi\seq B\),
then cut \(\Delta,\Pi\seq B\) into \(J[B]\seq C\).
The result is \(J[\Delta,\Pi]\seq C\).
\item For \(F=B/A\), cut \(\Delta\seq A\) into \(\Pi,A\seq B\),
then cut \(\Pi,\Delta\seq B\) into \(J[B]\seq C\).
The result is \(J[\Pi,\Delta]\seq C\).
\item For \(F=\dia A\), cut \(\Delta\seq A\) into \(K[\br{A}]\seq C\)
at the occurrence inside the brackets. This gives \(K[\br{\Delta}]\seq C\).
\item For \(F=\bx A\), cut \(\br{\Pi}\seq A\) into \(J[A]\seq C\).
The result is \(J[\br{\Pi}]\seq C\). \qedhere
\end{enumerate}
\end{proof}

\begin{corollary}\label{cor:rules}
Derivability from \(\Psi\) coincides with provability in \(\rulesys\).
In a proof in \(\rulesys\), each type is a subformula of an endsequent
type or an atom of \(\Psi\).
\end{corollary}
\begin{proof}
Each instance of \eqref{eq:hrules} is obtained by cutting its premises
into the corresponding assumption. Conversely, applying the atomic
rules to identities recovers the assumptions. Identities for complex
types are derivable by induction. For a product apply right and then
left introduction. For either division apply left introduction to the
two identities and discharge the argument by right introduction.
For \(\dia\) apply right and then left introduction, and for \(\bx\)
apply left and then right introduction. Lemma~\ref{lem:cut} now
handles each cut. The last assertion follows by reading the rules of
\(\rulesys\) from the conclusion to the premises.
\end{proof}

For a flat sequent of atoms, a proof in \(\rulesys\) uses only
\eqref{eq:hrules} and atomic identities. Reading the proof upwards
gives a derivation of the antecedent from the succedent by the
productions obtained by reversing the assumptions of \(\Psi\).
An identity leaves its atom unchanged.

We shall also use two consequences of Corollary~\ref{cor:rules}.
If the endsequent types contain no modalities, no modal rule can
occur in the proof. The antecedent must then be flat, since only
modal rules introduce structural brackets. If the atoms of the
endsequent are disjoint from those of \(\Psi\), the proof uses
no atomic rule. Indeed, reading upwards, a first such rule would
already require a succedent atom of \(\Psi\), and the logical rules
can only expose atoms of the endsequent.

\medskip
\begin{samepage}
\noindent\emph{Cut in the original presentation.}
Put \(\Phi_{\mathrm{id}}=\Phi\cup\{p\seq p\mid p\in\At\}\).
With \(\Phi\) as additional initial sequents, cut is admissible
if and only if \(\Phi_{\mathrm{id}}\) is closed under cuts between
its members.
Indeed, the result of such a cut is a sequent of atoms, so a
cut-free proof of it in this presentation must consist of a single
leaf. Conversely, repeat the induction of Lemma~\ref{lem:cut}
with the original initial sequents in place of the atomic rules
\eqref{eq:hrules}. Cuts with an identity are immediate. If one
premise is an assumption,
the cut type is atomic. A last logical inference on the right
cannot have this atom as its principal type, and a last logical
inference on the left must be a left rule. In either case the cut
permutes to a smaller height sum. When both premises are atomic
initial sequents, closure gives the required leaf.
\par
\end{samepage}

\section{The size of a derivation}\label{sec:complexity}

A single assumption may occur many times in a proof. Read upwards,
\(\hyptwo\) splits the antecedent into two nonempty lists, whereas
\(\hypone\) may change the succedent repeatedly without touching the
antecedent. We bound the number of splits by counting leaves and then
shorten each chain of unary steps.

Related \(\NP\) bounds for fragments of the Lambek calculus with
the unit were obtained by Dudakov, Karlov, Kuznetsov and Fofanova
\cite{DudakovEtAl2021}. They allow an exponential or a relevant
modality on formulas of Horn depth at most one. In our setting
the assumptions are given directly as sequents. We count occurrences
on both sides of a sequent and assume an explicit syntax-tree encoding
of types and structures, with atom names given by strings.

\begin{lemma}\label{lem:size}
Let a sequent have \(a\) atom occurrences, \(c\) logical connective
occurrences and \(b\) pairs of structural brackets. Let \(s\) be the
number of distinct atoms in the sequent and in \(\Psi\) together.
If it is provable in \(\rulesys\), it has a proof with \(O(s(a+c))\)
nodes. No sequent in that proof contains more than \(a\) atom
occurrences, \(c\) logical connectives or \(b+c\) pairs of brackets.
\end{lemma}
\begin{proof}
Read a proof from its endsequent towards its leaves. At a logical
inference the total number of connectives in the premises is one
less than in the conclusion. The atomic rules preserve this number.
All leaves are atomic identities, so the proof contains exactly
\(c\) logical inferences.

Let \(t\) be the number of two-premise logical inferences and \(h\)
the number of applications of \(\hyptwo\). Every rule except
\(\hyptwo\) preserves the total number of atom occurrences when read
upwards. At \(\hyptwo\) one succedent atom gives way to two, while the
antecedent is divided between the premises. The proof has \(t+h+1\)
leaves with two atom occurrences each. Counting these occurrences in
two ways gives
\begin{equation}\label{eq:count}
       a+h=2(t+h+1),\qquad h=a-2t-2\leq a-2 .
\end{equation}
The count is of occurrences, so the equality holds even if the
three atoms in an application of \(\hyptwo\) coincide.

Consider a maximal string of consecutive applications of \(\hypone\).
Its antecedent is constant. If a succedent recurs, the two sequents
are identical and the portion of the proof between them can be
deleted. Corollary~\ref{cor:rules} leaves at most \(s\) choices for
the succedent, so each shortened string has length at most \(s-1\).
Suppressing all unary atomic steps leaves
\(c+h+(t+h+1)\) nodes. Each shortened chain ends, reading upwards,
at a distinct remaining node. The proof therefore has at most
\(s(c+t+2h+1)\) nodes.

No individual premise of a logical rule contains more atom occurrences
than its conclusion. In \(\hyptwo\) each premise retains just part of
the antecedent and has one succedent atom, as does the conclusion.
The rule \(\hypone\) leaves the count unchanged. This gives the bound
\(a\) on each branch. Reading upwards can add at most one bracket
pair at each of the \(c\) logical inferences, and neither atomic rule
adds any.
\end{proof}

\begin{proof}[Proof of Theorem~\ref{thm:NP}]
Binarization takes polynomial time. By Lemma~\ref{lem:size} we can
record the entire proof tree, including each rule, its principal
occurrence or split position, and the index of any assumption used.
Indeed, the number of comma nodes is bounded by the number of type
occurrences, and every type contains an atom. The new atoms can be
named by strings of polynomial length. Thus the certificate has
polynomial length. Flattening the commas at each bracket level makes
every inference checkable in polynomial time.

For hardness, fix \(\Phi\). Given a sequent of the ordinary Lambek
calculus, rename its atoms injectively to avoid those of \(\Phi\),
and choose the private atoms of \(\Psi\) fresh for the renamed
sequent. The observations following Corollary~\ref{cor:rules} show that
the renamed sequent is derivable in either extension exactly when it
is derivable in the pure ordinary calculus. Renaming is reversible on
these pure proofs. The result now follows from the \(\NP\)-hardness
of derivability in \(\LC\) \cite{Pentus2006}. For the uniform problem
take \(\Phi=\varnothing\).
\end{proof}

\section{Interpolation by graph distance}\label{sec:distance}

Suppose that \(K[X]\seq B\) is derivable. A type \(E\) interpolates
the indicated occurrence of \(X\) if
\begin{equation}\label{eq:interpolant}
             X\seq E \qquad\text{and}\qquad K[E]\seq B
\end{equation}
are both derivable. We call these the \emph{inner} and \emph{outer}
sequents. There is always such a type. Replace the commas of \(X\)
by products and its brackets by diamonds. The right rules derive
the inner sequent and the left rules give the outer one from
\(K[X]\seq B\). This choice of \(E\) grows with \(X\). For the
grammar construction we need to find a proper fragment of at least
two types whose interpolant is small enough to replace it. Here
interpolation is understood in the sense of \eqref{eq:interpolant},
without a common-vocabulary condition.

\subsection{Boundaries and distances}\label{subsec:distances}

Following Kanazawa \cite{Kanazawa2018}, we measure types by
\[
\begin{aligned}
 \size{p}&=1,\\
 \size{A\cdot B}=\size{A\ldiv B}=\size{B/A}&=\size{A}+\size{B},\\
 \size{\dia A}=\size{\bx A}&=\size{A}+2 .
\end{aligned}
\]
Each list of \(k\) items has \(k+1\) boundary positions. The end of
one item is the beginning of the next. In \(A,\br{B,C},D\) there
are four outer positions and three inner ones. The two ends of
\(\br{B,C}\) in the outer list are distinct from the ends of \(B,C\)
in the inner list. A \emph{fragment} is a nonempty interval of items
in one list. It is precisely a possible occurrence of \(X\) in a
decomposition \(K[X]\). For instance, \(B,C\) and
\(A,\br{B,C}\) are fragments of the displayed structure, whereas
\(A,B\) would cross a bracket boundary.

All graphs are finite, simple and undirected. A graph is
\emph{chordal} if every simple cycle of length at least four has an
edge joining two nonconsecutive vertices of the cycle. Write
\(d_G(u,v)\), or \(d(u,v)\) when \(G\) is clear, for the length of
a shortest path from \(u\) to \(v\). The \emph{span} of a fragment
is the distance between its endpoints.

\begin{lemma}[Distance interpolation]\label{lem:distance}
From a proof of \(\Gamma\seq B\) in \(\rulesys\) one can construct a
connected chordal graph \(G\) and mark its vertices by the boundary
positions of \(\Gamma\), with distinct vertices for distinct positions.
Some vertices may be unmarked. The following properties hold.
\begin{enumerate}[label=\textup{(\roman*)}]
\item If a type \(A\) occurs as an item of \(\Gamma\) with endpoints
\(u,v\), then \(d(u,v)\leq\size{A}\). For each bracketed item, the
outer left endpoint is adjacent to the inner left endpoint, and the
outer right endpoint is adjacent to the inner right endpoint.
\item If \(x,y\) are the outermost endpoints of \(\Gamma\), then
\(d(x,y)\leq\size{B}\).
\item For every fragment \(X\) of \(\Gamma=K[X]\) with endpoints \(u,v\)
there is a type \(E\) such that
\[
  X\seq E,\qquad K[E]\seq B
  \quad\text{are provable in }\rulesys,\qquad
  \size{E}\leq d(u,v).
\]
The atoms of \(E\) occur in the given proof. In the ordinary calculus
\(E\) is modality-free.
\end{enumerate}
\end{lemma}

\begin{proof}[Proof of Lemma~\ref{lem:distance}]
We argue by induction on the derivation. We always take disjoint
copies of the premise graphs before identifying vertices.
Gluing chordal graphs along a vertex or an edge preserves chordality
and all distances within each graph. In the vertex case a simple cycle
lies on one side. In the edge case the common edge is a chord of any
simple cycle visiting vertices exclusive to both sides. A detour through
the other graph may be replaced by the common vertex or edge. Adding
a new leaf is a special case of gluing at a vertex.

When a boundary position disappears, we erase its mark but keep
the vertex and all its edges. A shortest path may therefore pass
through positions that no longer occur in the antecedent.

\subsection{The atomic inferences}\label{subsec:atomic}

For \(p\seq p\) take a single edge and interpolate by \(p\).
An application of \(\hypone\) leaves the graph unchanged. Both
succedents have size one, and applying \(\hypone\) to the outer
sequent preserves the interpolant.

Consider an instance of the binary rule
\[
       \step{\Gamma\seq p\qquad\Delta\seq q}
            {\Gamma,\Delta\seq r}{\hyptwo}.
\]
Let \(G_1,G_2\) be the premise graphs, with distances \(d_1,d_2\).
Identify the end of \(\Gamma\) with the beginning of \(\Delta\) and
call this vertex \(z\). Write \(x\) for the beginning of \(\Gamma\)
and \(y\) for the end of \(\Delta\). By (ii) the distinct endpoints of
each premise are adjacent. Add the edge \(xy\). Equivalently, glue
\(G_1\) and \(G_2\) to the triangle \(xzy\) along \(xz\) and \(zy\).
The graph is chordal, the old distances are unchanged, and
\(d(x,y)=1=\size{r}\).

For a fragment lying in one premise, use its interpolant and reapply
\(\hyptwo\) to its outer sequent and the unchanged premise. Every
other fragment lies at the outer level. Write
\[
  \Gamma=\Gamma_1,\Gamma_2,\qquad
  \Delta=\Delta_1,\Delta_2,\qquad
  X=\Gamma_2,\Delta_1
\]
with \(\Gamma_2\) and \(\Delta_1\) both nonempty. If \(u,v\) are
the endpoints of \(X\), then
\begin{equation}\label{eq:two-paths}
 d(u,v)=\min\{\,d_1(u,z)+d_2(z,v),\
                  d_1(u,x)+1+d_2(y,v)\,\}.
\end{equation}
Both sums are lengths of walks. A shortest path through \(z\) has
length at least the first sum, since the premise graphs are isometric
subgraphs. A shortest path avoiding \(z\) crosses \(xy\) exactly
once, from \(x\) to \(y\), and has length at least the second sum.

\proofcase{Through \(z\).}
Interpolate \(\Gamma_2\) in the first premise and \(\Delta_1\) in the
second. This gives
\[
 \Gamma_2\seq P,\quad \Gamma_1,P\seq p,\qquad
 \Delta_1\seq Q,\quad Q,\Delta_2\seq q .
\]
Product right gives \(X\seq P\cdot Q\). Apply \(\hyptwo\) to the two
outer sequents and then product left to obtain
\(\Gamma_1,P\cdot Q,\Delta_2\seq r\). The size of \(P\cdot Q\) is
at most the first sum in \eqref{eq:two-paths}.

\proofcase{Through \(xy\).}
Suppose first that both outside fragments \(\Gamma_1\) and
\(\Delta_2\) are nonempty. Interpolating them gives
\[
 \Gamma_1\seq C,\quad C,\Gamma_2\seq p,\qquad
 \Delta_1,D\seq q,\quad \Delta_2\seq D
\]
with \(\size{C}\leq d_1(u,x)\) and \(\size{D}\leq d_2(y,v)\).
The middle two sequents give the inner sequent
\begin{equation}\label{eq:inner-tree}
 \step{\displaystyle
   \step{\displaystyle
     \step{C,\Gamma_2\seq p\qquad\Delta_1,D\seq q}
          {C,\Gamma_2,\Delta_1,D\seq r}{\hyptwo}}
        {C,\Gamma_2,\Delta_1\seq r/D}{/R}}
      {\Gamma_2,\Delta_1\seq C\ldiv(r/D)}{\backslash R}.
\end{equation}
The other two sequents give the outer sequent
\begin{equation}\label{eq:outer-tree}
 \step{\Gamma_1\seq C\qquad
   \displaystyle\step{\Delta_2\seq D\qquad r\seq r}
        {r/D,\Delta_2\seq r}{/L}}
      {\Gamma_1,C\ldiv(r/D),\Delta_2\seq r}{\backslash L}.
\end{equation}
The atom \(r\) in the numerator contributes exactly one to the size,
corresponding to the new edge \(xy\). Indeed,
\[
  \size{C\ldiv(r/D)}
       =\size{C}+1+\size{D}
       \leq d_1(u,x)+1+d_2(y,v).
\]
If only \(\Gamma_1\) is empty, \(u=x\). Use \(\Gamma_2\seq p\) directly,
omit the two \(\backslash\)-inferences and take \(r/D\).
If only \(\Delta_2\) is empty, \(v=y\) and the same construction with
the two \(/\)-inferences omitted gives \(C\ldiv r\).
If both are empty, take \(r\) itself. All right rules leave at least
the fragment \(X\) in the antecedent. Choosing the shorter of the
two bounds proves (iii) for \(\hyptwo\).

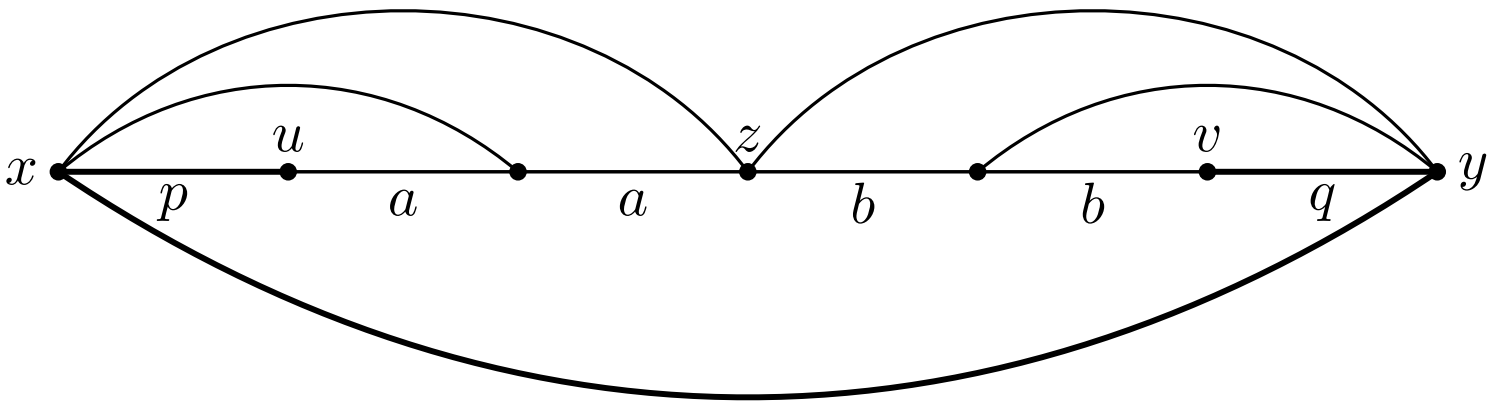
\begin{figure}[tbp]
\centering
\begin{tikzpicture}[x=1.52cm,y=1cm, line cap=round, line join=round]
  \foreach \i in {0,...,6} \coordinate (v\i) at (\i,0);
  \draw[line width=0.65pt] (v0) -- (v6);
  \draw[line width=0.6pt] (v0) to[bend left=40] (v2)
                          (v4) to[bend left=40] (v6);
  \draw[line width=0.6pt] (v0) to[bend left=53] (v3)
                          (v3) to[bend left=53] (v6);
  \draw[line width=1.12pt] (v0) to[bend right=34] (v6);
  \draw[line width=1.12pt] (v0) -- (v1) (v5) -- (v6);
  \foreach \i/\atom in {0/p,1/a,2/a,3/b,4/b,5/q}
     \node at (\i+0.5,-0.205) {\(\atom\)};
  \foreach \i in {0,...,6} \fill (v\i) circle[radius=1.65pt];
  \node[left] at (v0) {\(x\)};
  \node[right] at (v6) {\(y\)};
  \node[above] at (v1) {\(u\)};
  \node[above] at (v3) {\(z\)};
  \node[above] at (v5) {\(v\)};
\end{tikzpicture}
\caption{The proof graph for Example~\ref{ex:short}.
The four edges along the baseline from \(u\) to \(v\) pass through
\(z\). The heavier path uses the edge \(xy\) added at the last inference.
Each arc counts as one edge.}\label{fig:short}
\end{figure}

\begin{example}\label{ex:short}
Let \(\Psi\) consist of \(p,a\seq p\), \(b,q\seq q\) and \(p,q\seq r\),
where the five atoms are distinct. Apply the first rule twice, appending
one \(a\) at a time, and the second twice, prepending one \(b\) at a
time. The last inference is
\[
    \step{p,a,a\seq p\qquad b,b,q\seq q}
         {p,a,a,b,b,q\seq r}{\hyptwo}.
\]
For \(X=a,a,b,b\), the two lengths in \eqref{eq:two-paths} are
\(2+2\) and \(1+1+1\), respectively (Figure~\ref{fig:short}).
Combining the two inside fragments by product gives
\((a\cdot a)\cdot(b\cdot b)\), of size four. Using the two outside
atoms gives
\[
  a,a,b,b\seq p\ldiv(r/q),\qquad
  p,p\ldiv(r/q),q\seq r .
\]
Here \(\size{p\ldiv(r/q)}=3=d(u,v)\).
\end{example}

\subsection{Product and division}

\proofcase{Product left.}
When \(A,B\) becomes \(A\cdot B\), erase the mark between \(A\)
and \(B\). The triangle inequality gives the span bound for the new
type. A fragment containing \(A\cdot B\) corresponds to a fragment
containing both \(A\) and \(B\) in the premise. Apply product left
in the inner sequent of that interpolation. This includes a fragment
at an enclosing level which contains the whole site of the inference.
For every disjoint fragment apply product left in the outer sequent.
In either case the endpoints keep their old distance.

\proofcase{Product right.}
Glue the two premise graphs at the common boundary \(z\) of
\(\Gamma\) and \(\Delta\). The distance between the outer endpoints
is the sum of the two old spans, hence at most \(\size{A}+\size{B}\).
A fragment in one premise keeps its interpolant, with product right
reapplied to the outer sequent. For a crossing fragment use the
construction through \(z\) in Section~\ref{subsec:atomic}. Specifically,
from \(\Gamma_1,P\seq A\) and \(Q,\Delta_2\seq B\) obtain
\(\Gamma_1,P,Q,\Delta_2\seq A\cdot B\), and fold \(P,Q\) into
\(P\cdot Q\). Here every path crossing from one graph to the other
passes through \(z\).

\proofcase{Division right.}
In the step from \(A,\Gamma\seq B\) to \(\Gamma\seq A\ldiv B\)
erase the mark at the left end of \(A\). The new outer span is at
most the span of \(A\) plus the old outer span. For \(B/A\) erase the
rightmost mark in \(\Gamma,A\seq B\), with the same estimate.
Each fragment of \(\Gamma\) was a fragment of the premise. Reapply
the right rule to the outer sequent of its interpolation. This sequent
still has an item left after the discharge, namely the interpolant.

\proofcase{The rule \((\backslash L)\).}
Write the inference as
\begin{equation}\label{eq:leftdivision}
 \step{\Pi\seq A\qquad J[\Gamma,B,\Delta]\seq C}
      {J[\Gamma,\Pi,A\ldiv B,\Delta]\seq C}{\backslash L},
\end{equation}
where \(\Gamma,B,\Delta\) is the entire list at the level of the
indicated \(B\), so \(J[-]\) encloses that level. Let \(G_1\) be the
graph for the argument premise \(\Pi\seq A\), with outer endpoints
\(x,y\), and \(G_2\) the graph for the other premise. Identify \(x\)
with the left endpoint of \(B\) in \(G_2\), and let \(z\) be its
right endpoint. The new item \(A\ldiv B\) has endpoints \(y,z\).
Hence
\[
 d(y,z)=d_1(y,x)+d_2(x,z)\leq\size{A}+\size{B}.
\]
The outer endpoints of the second premise, and those of the list
inside \(J[-]\), stay in place.

In three cases an interpolant from one premise suffices.
If \(X\) lies in \(\Pi\), the outer sequent for \(X\) replaces the
argument premise of \eqref{eq:leftdivision}. If \(X\) is disjoint from
the replacement \(\Pi,A\ldiv B\), its outer sequent replaces the
second premise. If \(X\) contains the entire replacement, interpolate
the corresponding fragment with \(B\) in its place in the second
premise. Apply \((\backslash L)\) in the inner sequent at that \(B\).
This includes all cases in which \(X\) contains the replacement at
a deeper level. In these three cases both endpoints belong to a single
premise graph.

The remaining possibilities occur at the displayed list in
\eqref{eq:leftdivision}. In each, the two endpoints are on opposite
sides of the gluing vertex \(x\).

\smallskip
\noindent\emph{The fragment enters \(\Pi\) from the left and stops
before \(A\ldiv B\).}
Write \(\Gamma=\Gamma_1,\Gamma_2\) and \(\Pi=U,V\), so that
\(X=\Gamma_2,U\), with both pieces nonempty and \(V\) possibly
empty. Interpolate \(\Gamma_2\) and \(U\) in their respective premises,
obtaining
\[
\begin{array}{ll}
 \Gamma_2\seq D, & J[\Gamma_1,D,B,\Delta]\seq C,\\
 U\seq E,        & E,V\seq A .
\end{array}
\]
The desired sequents are
\[
 \Gamma_2,U\seq D\cdot E,\qquad
 J[\Gamma_1,D\cdot E,V,A\ldiv B,\Delta]\seq C.
\]
Use product right for the first, and \((\backslash L)\) followed by
product left for the second. If \(u,v\) are the endpoints of \(X\),
the size of \(D\cdot E\) is at most \(d_2(u,x)+d_1(x,v)=d(u,v)\).

\smallskip
\noindent\emph{The fragment contains \(A\ldiv B\) and omits a
nonempty prefix of \(\Pi\).}
Write \(\Pi=U,V\) with \(U\) nonempty and
\(\Delta=\Delta_1,\Delta_2\). Then \(X=V,A\ldiv B,\Delta_1\).
Interpolate the omitted prefix \(U\) in the first premise and the
interval \(B,\Delta_1\) in the second. This gives
\[
\begin{array}{ll}
 U\seq D,          & D,V\seq A,\\
 B,\Delta_1\seq E, & J[\Gamma,E,\Delta_2]\seq C .
\end{array}
\]
From \(D,V\seq A\) and \(B,\Delta_1\seq E\) derive
\(D,V,A\ldiv B,\Delta_1\seq E\) by \((\backslash L)\).
Discharge \(D\) by \((\backslash R)\). Another application of
\((\backslash L)\), now with \(U\seq D\) as its argument, gives the
outer sequent. We have obtained
\[
 V,A\ldiv B,\Delta_1\seq D\ldiv E,\qquad
 J[\Gamma,U,D\ldiv E,\Delta_2]\seq C .
\]
Writing \(u,v\) for the endpoints of \(X\), we have
\(\size{D\ldiv E}\leq d_1(x,u)+d_2(x,v)=d(u,v)\).
The discharge is legitimate even if \(V\) and \(\Delta_1\) are
both empty, since \(X\) contains \(A\ldiv B\).

\proofcase{The rule \((/L)\).}
The two premises are as in \eqref{eq:leftdivision}. The conclusion
is \(J[\Gamma,B/A,\Pi,\Delta]\seq C\). Glue the \emph{right}
endpoint \(x\) of \(\Pi\) to the right endpoint of \(B\).
The endpoints of \(B/A\) are now the old left endpoints of \(B\)
and \(\Pi\), at distance at most \(\size{B}+\size{A}\) via \(x\).
If the fragment lies in \(\Pi\), use the outer sequent of its
interpolation as the argument premise of \((/L)\). If the fragment
is disjoint from \(B/A,\Pi\), use its outer sequent as the main
premise. If it contains the whole block, interpolate the corresponding
fragment in the second premise and apply \((/L)\) at \(B\) in the
inner sequent.

For a fragment \(V,\Delta_1\) with both pieces nonempty, write
\(\Pi=U,V\) and \(\Delta=\Delta_1,\Delta_2\). The interpolations
\[
 V\seq D,\quad U,D\seq A,\qquad
 \Delta_1\seq E,\quad J[\Gamma,B,E,\Delta_2]\seq C
\]
give \(V,\Delta_1\seq D\cdot E\) by product right. Apply \((/L)\)
and product left to get \(J[\Gamma,B/A,U,D\cdot E,\Delta_2]\seq C\).
The two summands bounding the size are the distances from the start
of \(V\) to \(x\) and from \(x\) to the end of \(\Delta_1\).

Finally, write \(\Gamma=\Gamma_1,\Gamma_2\), \(\Pi=V,U\) with \(U\)
nonempty, and take \(X=\Gamma_2,B/A,V\). Either or both of
\(\Gamma_2,V\) may be empty. Interpolation gives
\[
 U\seq D,\quad V,D\seq A,\qquad
 \Gamma_2,B\seq E,\quad J[\Gamma_1,E,\Delta]\seq C .
\]
From the middle two sequents derive \(\Gamma_2,B/A,V,D\seq E\).
Discharging \(D\) on the right, and using the other two sequents
for \((/L)\), gives
\[
 \Gamma_2,B/A,V\seq E/D,\qquad
 J[\Gamma_1,E/D,U,\Delta]\seq C .
\]
If \(u,v\) are the endpoints of \(X\), the pieces
\(\Gamma_2,B\) and \(U\) have spans \(d_2(u,x)\) and \(d_1(x,v)\),
respectively. Hence
\(\size{E/D}\leq d_2(u,x)+d_1(x,v)=d(u,v)\).

\subsection{The bracket modalities}

The two rules which create a structural bracket introduce two
additional vertices. The other two rules remove marks. We retain
the edge at each end of a bracket even when one of its endpoints
loses its mark.

\proofcase{The rule \((\dia L)\).}
In passing from \(K[\br{A}]\seq C\) to \(K[\dia A]\seq C\), erase
the marks at the two inner endpoints of \(\br{A}\). The two bracket
edges and a shortest path across \(A\) give the bound
\(1+\size{A}+1=\size{\dia A}\) for the outer span. Each fragment of
the conclusion corresponds to a fragment of the premise. If the
fragment contains the new item, apply \((\dia L)\) in its inner
sequent, and otherwise in its outer sequent.

\proofcase{The rule \((\bx R)\).}
From \(\br{\Gamma}\seq A\) infer \(\Gamma\seq\bx A\).
Erase the two outermost marks. The distance between the new
outermost positions is at most the former outer span plus two,
hence at most \(\size{\bx A}\). Interpolate inside the old brackets
and repeat \((\bx R)\) on the outer sequent.

\proofcase{The rule \((\dia R)\).}
From \(\Gamma\seq A\) infer \(\br{\Gamma}\seq\dia A\). Attach a
new leaf to each of the old outer endpoints \(x,y\). The two leaves
are the new outer endpoints, at distance \(d(x,y)+2\). Old fragments
keep their interpolants by \((\dia R)\) on their outer sequents.
There is just one new fragment, the whole of \(\br{\Gamma}\).
Interpolate the whole antecedent of the premise to get
\[
       \Gamma\seq E,\qquad E\seq A,\qquad \size{E}\leq d(x,y).
\]
The first sequent gives \(\br{\Gamma}\seq\dia E\), and the second
gives \(\dia E\seq\dia A\) by \((\dia R)\) and \((\dia L)\).
We have \(\size{\dia E}\leq d(x,y)+2\). Taking \(\dia A\)
directly would give no such bound, since \(\size{A}\) can exceed
\(d(x,y)\).

\proofcase{The rule \((\bx L)\).}
From \(K[A]\seq C\) infer \(K[\br{\bx A}]\seq C\). Keep the old
endpoints \(x,y\) of \(A\) as the outer endpoints of the new bracket
and attach a new leaf at each as the corresponding inner endpoint.
The new item \(\bx A\) has span \(d(x,y)+2\leq\size{\bx A}\).
For fragments on the old levels repeat \((\bx L)\) in the inner or
outer sequent according as the replacement is inside or outside the
fragment. For the single fragment \(\bx A\) at the new level,
interpolate the occurrence of \(A\) in the premise, obtaining
\[
      A\seq E,\qquad K[E]\seq C,\qquad \size{E}\leq d(x,y).
\]
Apply \((\bx L)\) and then \((\bx R)\) to \(A\seq E\), and
\((\bx L)\) to \(K[E]\seq C\). This gives
\[
      \bx A\seq\bx E,\qquad K[\br{\bx E}]\seq C
\]
with \(\size{\bx E}\leq d(x,y)+2\), as required.

All the gluings identify only the two marks that become a single
boundary in the conclusion. All endpoints added by the modal rules
are distinct from the old ones. The construction uses atoms from the
proof and introduces modalities into interpolants only at modal inferences.
\end{proof}

\section{From bounded interpolation to a finite grammar}\label{sec:grammar}

Let \(P\) be a finite set of atoms containing those of \(\Psi\).
For a positive integer \(m\) put
\[
  T_m(P)=\{A:\text{\(A\) is a type over \(P\) and }\size{A}\leq m\}.
\]
Here we use the type language of the calculus in question. A type
with \(\ell\) atom occurrences and \(j\) modalities has
\(\ell-1\) binary connectives and size \(\ell+2j\). Thus \(T_m(P)\)
is finite and effectively enumerable. We first show that for odd
\(m\) a flat antecedent can be shortened without leaving \(T_m(P)\).

\subsection{Two decompositions}

\begin{lemma}[Binary reduction]\label{lem:flat}
Let \(m\) be a positive odd integer and \(n\geq3\). If
\(A_1,\ldots,A_n\seq B\) is derivable from \(\Psi\) and
\(A_1,\ldots,A_n,B\in T_m(P)\), then for some \(1\leq i<n\)
and some \(E\in T_m(P)\) both
\[
 A_i,A_{i+1}\seq E
 \qquad\text{and}\qquad
 A_1,\ldots,A_{i-1},E,A_{i+2},\ldots,A_n\seq B
\]
are derivable from \(\Psi\).
\end{lemma}
\begin{proof}
Take a proof in \(\rulesys\) and the graph \(G\) of
Lemma~\ref{lem:distance}. Let \(v_0,\ldots,v_n\) mark the boundary
positions in order. The \(m\)-th power \(G^m\) joins distinct
vertices at distance at most \(m\) in \(G\). By a theorem of
Balakrishnan and Paulraja \cite[Theorem~1]{BalakrishnanPaulraja1983},
odd powers of chordal graphs are chordal. Appendix~\ref{app:graph}
gives a direct proof for the graphs used here.

Consecutive boundary vertices are adjacent in \(G^m\) by the bounds
on the \(A_i\). The bound on \(B\) supplies the closing edge \(v_nv_0\).
Hence \(v_0,v_1,\ldots,v_n,v_0\) is a simple cycle of length at
least four. Among its chords \(v_s v_t\), with \(s<t\), choose
one minimizing \(t-s\). Then \(t-s=2\). Indeed, if \(t-s>2\),
the cycle \(v_s,v_{s+1},\ldots,v_t,v_s\) would itself have a
chord. This would also be a chord of the original cycle, with
smaller index difference.

Put \(i=s+1\). By Lemma~\ref{lem:distance}(iii) the adjacent pair
\(A_i,A_{i+1}\) has an interpolant \(E\) with
\(\size{E}\leq d_G(v_{i-1},v_{i+1})\leq m\).
Its atoms belong to \(P\) by Corollary~\ref{cor:rules} and
Lemma~\ref{lem:distance}. Thus \(E\in T_m(P)\).
\end{proof}

For a bracketed antecedent we can specify in advance which pair of
brackets to remove. The following version of J\"ager's decomposition
lemma \cite{Jager2003} extends the argument in
\cite[Lemmas~6 and~7 of the preprint]{Kanazawa2018} to the atomic rules.

\begin{lemma}[A specified pair of brackets]\label{lem:bracket}
Suppose \(K[\br{X}]\seq B\) is derivable from \(\Psi\), with all its
types in \(T_m(P)\). For the indicated occurrence of \(\br{X}\)
there is a type \(D\) over \(P\) with \(\size{D}\leq m-2\) such that
both sequents in at least one of the following rows are derivable
from \(\Psi\).
\begin{align}
       X&\seq D,       & K[\dia D]&\seq B, \label{eq:brdia}\\
       X&\seq\bx D,    & K[D]&\seq B.       \label{eq:brbox}
\end{align}
\end{lemma}
\begin{proof}
Take a proof in \(\rulesys\) and induct on its height. If the last
inference created the specified brackets, there are two possibilities.
For \((\dia R)\) the context is the hole itself and \(B=\dia D\).
The premise and the identity on \(\dia D\) give \eqref{eq:brdia}.
For \((\bx L)\) we have \(X=\bx D\). The identity on \(\bx D\)
and the premise give \eqref{eq:brbox}. In either case the size of the
indicated modal type is \(\size{D}+2\leq m\).

Otherwise the chosen pair has a unique occurrence in one premise.
All types in that premise still belong to \(T_m(P)\). Read upwards,
the logical rules take subformulas, and the atomic rules introduce
only atoms of \(\Psi\). Apply the induction hypothesis to this
premise. It remains to determine in which of the two resulting
sequents to repeat the last inference.

If a left rule changes the list strictly inside the chosen brackets,
repeat it in the inner sequent. For example, a replacement of \(F\)
by \(\Pi,A\ldiv F\) in \(X\) uses the unchanged argument proof
\(\Pi\seq A\) and the inner sequent with succedent \(D\) or \(\bx D\).
The outer sequent has already replaced the whole bracketed list by
a single type. If instead the chosen brackets lie in the argument
premise of a division-left rule, its outer sequent is the new argument
premise. Combine this with the original main premise. The inner sequent
is unchanged. For a left rule acting elsewhere, repeat the rule on
the outer sequent. This covers disjoint replacements and changes at
an enclosing level, since no left rule splits a bracketed item.

A right rule retains the chosen brackets in its antecedent. Repeat
it in the outer sequent, keeping the other premise of product right
when applicable. In the case of \((\bx R)\), the brackets removed by
the inference surround the chosen pair.

The rule \(\hypone\) changes only the succedent of the outer
sequent. For \(\hyptwo\), suppose for instance that its premises
are \(J[\br{X}]\seq p\) and \(\Delta\seq q\), and its conclusion
has succedent \(r\). Write \(F=\dia D\) in \eqref{eq:brdia}
and \(F=D\) in \eqref{eq:brbox}. From \(J[F]\seq p\) and
\(\Delta\seq q\) we obtain \(J[F],\Delta\seq r\). If the brackets
are in the second premise we obtain \(\Gamma,J[F]\seq r\) from
\(\Gamma\seq p\) and \(J[F]\seq q\). Both times the inner sequent
is unchanged. No split can pass through a bracketed item, and its
replacement by one type preserves nonemptiness.
\end{proof}

\subsection{Construction and equivalence}

Fix a grammar \(\Gr=(\Sigma,I,S)\) and binarize \(\Phi\) to get
\(\Psi\) as in Lemma~\ref{lem:binary}. Let \(P\) consist of the
atoms of \(\Psi\), of \(S\), and of all types in the lexicon.
Take \(m\) to be the least positive odd integer at least as large as
the size of \(S\) and of every lexical type. Write \(T=T_m(P)\).
In particular, \(P\) includes the auxiliary atoms, which can occur in
interpolants even though they occur in neither \(I\) nor \(S\).

Define a context-free grammar \(\CFG\) over \(\Sigma\) with
nonterminals \(\nt{A}\) for \(A\in T\), start symbol \(\nt{S}\),
and productions
\begin{equation}\label{eq:productions}
\begin{array}{@{}r@{\;}c@{\;}l@{\qquad}l@{}}
 \nt{A} &\to& a                  & A\in I(a),\\
 \nt{B} &\to& \nt{A}             & \vdash_\Psi A\seq B,\\
 \nt{C} &\to& \nt{A}\nt{B}       & \vdash_\Psi A,B\seq C,\\[2pt]
 \nt{\dia D} &\to& \nt{D}        & \size{D}\leq m-2,\\
 \nt{D} &\to& \nt{\bx D}         & \size{D}\leq m-2 .
\end{array}
\end{equation}
All types in the table belong to \(T\). Use the last two rows only
for the calculus with brackets. The derivability tests in the second
and third rows involve only flat antecedents of length one or two,
even in the modal case. There are finitely many tests, each decidable
by Theorem~\ref{thm:NP}.

For example, let \(I(a)=\{\bx p\}\) and \(S=\dia p\), with no
assumptions. From \(p\seq p\) we get \(\br{\bx p}\seq p\) by
\((\bx L)\) and then \(\br{\br{\bx p}}\seq\dia p\) by \((\dia R)\).
The last two rows of \eqref{eq:productions} account for one pair of
brackets each in the derivation
\[
       \nt{\dia p}\ \Longrightarrow\ \nt{p}\
       \Longrightarrow\ \nt{\bx p}\ \Longrightarrow\ a .
\]

\begin{lemma}\label{lem:equivalence}
The grammar \(\CFG\) generates \(\lang_\Phi(\Gr)\).
\end{lemma}
\begin{proof}
\emph{Soundness.} Let a finite parse tree rooted at \(\nt{B}\) yield
a word \(w\). By induction on this tree we assign a lexical type to
each letter of \(w\) and find a structure \(\Gamma\) with these
types as its yield such that \(\vdash_\Psi\Gamma\seq B\).
A lexical production uses identity. The next two rows of
\eqref{eq:productions} use one or two cuts into the sequent justifying
the production, in the order of the children. The last two rows
use the inferences
\[
 \step{\Delta\seq D}{\br{\Delta}\seq\dia D}{\dia R}
 \qquad\qquad
 \step{\Delta\seq\bx D\qquad
       \displaystyle\step{D\seq D}{\br{\bx D}\seq D}{\bx L}}
      {\br{\Delta}\seq D}{\cutrule}.
\]
They preserve the yield. At the root \(\nt{S}\) the types in the
antecedent are lexical and the succedent is \(S\). We may therefore
return to \(\Phi\) by Lemma~\ref{lem:binary}.

\emph{Completeness.} We prove a statement about nonterminal strings.
If \(\vdash_\Psi\Gamma\seq B\), with
\(\yield(\Gamma)=A_1,\ldots,A_n\) and \(A_1,\ldots,A_n,B\in T\),
then
\begin{equation}\label{eq:complete}
              \nt{B}\ \Longrightarrow_{\CFG}^{*}\
                            \nt{A_1}\cdots\nt{A_n}.
\end{equation}
Induct lexicographically on the number of pairs of structural brackets
in \(\Gamma\) and on \(n\).

Suppose \(\Gamma=K[\br{X}]\). Apply Lemma~\ref{lem:bracket} to
this occurrence of \(\br{X}\). The antecedents of both resulting
sequents have fewer bracket pairs, and \(D,\dia D,\bx D\) belong
to \(T\). In \eqref{eq:brdia}, apply the induction hypothesis to
\(K[\dia D]\seq B\). In the resulting string replace the designated
\(\nt{\dia D}\) by \(\nt{D}\), then expand it using the induction
hypothesis for \(X\seq D\). In \eqref{eq:brbox}, start with
\(K[D]\seq B\), replace \(\nt{D}\) by \(\nt{\bx D}\), and use the
induction hypothesis for \(X\seq\bx D\). In both cases this gives
\eqref{eq:complete}.

For a flat antecedent of length one or two, \eqref{eq:complete}
follows from the second or third row of \eqref{eq:productions}.
For \(n\geq3\) take \(i,E\) from Lemma~\ref{lem:flat}. Apply
the induction hypothesis to the shortened antecedent of length
\(n-1\). The third row of \eqref{eq:productions} supplies
\(\nt{E}\to\nt{A_i}\nt{A_{i+1}}\), so one further step gives
\eqref{eq:complete}.
Starting with a witnessing sequent for \(w\in\lang_\Phi(\Gr)\),
use Lemma~\ref{lem:binary}, apply \eqref{eq:complete} with \(B=S\),
and finish with the lexical productions.
\end{proof}

\subsection{Keeping the assumptions fixed}

For the converse we use the classical construction of a categorial
grammar from a context-free grammar \cite{BarHillelEtAl1960}.
We give the details because \(\Phi\) is fixed in advance and the
grammar for \(\LB(\Phi)\) may choose its brackets freely.

\begin{proof}[Proof of Theorem~\ref{thm:grammar}]
Lemma~\ref{lem:equivalence} proves the effective inclusion in the
context-free languages. Every word generated is nonempty by
Definition~\ref{def:grammar}. Fix \(\Phi\) and its binary expansion
\(\Psi\). The empty language is generated by a lexicon assigning
no types. For any other context-free language omitting the empty
word take a grammar in Greibach normal form \cite{Greibach1965}.
Identify its nonterminals with distinct atoms occurring in neither
\(\Phi\) nor \(\Psi\), and keep the start symbol as goal.
For each production
\[
                X\to aY_1\cdots Y_k \qquad (k\geq0)
\]
assign to \(a\) the type \(T(X,Y_1\ldots Y_k)\) defined by
\begin{equation}\label{eq:gnf}
  T(X,\varepsilon)=X,\qquad
  T(X,Y_1\ldots Y_k)=T(X,Y_2\ldots Y_k)/Y_1\quad(k\geq1).
\end{equation}
Here \(\varepsilon\) denotes the empty string of child labels.
For example, \(X\to aYZ\) assigns \((X/Z)/Y\) to \(a\).

A parse tree rooted at \(X\) gives a flat proof with succedent \(X\).
For a leaf production \(X\to a\), use \(X\seq X\). Otherwise let
the \(k\) subtrees give \(\Pi_i\seq Y_i\). Beginning with \(X\seq X\),
apply \((/L)\) with the argument premises in the order
\(k,k-1,\ldots,1\). This yields
\[
       T(X,Y_1\ldots Y_k),\Pi_1,\ldots,\Pi_k\seq X .
\]

Conversely, take a witnessing sequent for a word in the type grammar.
By Lemma~\ref{lem:binary} and Corollary~\ref{cor:rules} it has a
proof in \(\rulesys\). The endsequent has no modalities and shares
no atoms with \(\Psi\), so the proof is flat and uses no atomic rule.
Reading upwards, the only possible logical rule is \((/L)\).
Indeed, the succedent is atomic and removing an outer division in
\eqref{eq:gnf} leaves a type of the same form. The argument premise
again has an atomic succedent.

Regard a type of the form \eqref{eq:gnf} as a node labelled \(X\)
with ordered child labels \(Y_1,\ldots,Y_k\). We claim that the list
of types in each sequent of the proof is the preorder traversal of
a single ordered tree with the prescribed child labels and with root
label the succedent. An identity gives a one-node tree. For an
application of \((/L)\) take the tree given by the main premise
and locate the node corresponding to the designated occurrence of
\(B\). Replacing \(B\) by \(B/A\) adds \(A\) at the front of that
node's list of child labels. Insert the tree for the argument premise
\(\Pi\seq A\) as its first child. The preorder traversal replaces
exactly \(B\) by \(B/A,\Pi\), preserving the order of all earlier
children. This proves the claim. At the endsequent each node carries
a lexical type for the corresponding letter. Reading off its
production therefore gives a parse of the original word in the
Greibach grammar.
\end{proof}

\begin{corollary}\label{cor:parsing}
For a fixed grammar and fixed finite \(\Phi\), membership of a word of
length \(n\geq1\) is decidable in time \(O(n^3)\) and space \(O(n^2)\)
in either calculus.
\end{corollary}
\begin{proof}
Construct \(\CFG\) once. For each nonterminal \(U\) compute all
nonterminals \(V\) reachable from \(U\) by zero or more unit
productions, including those for brackets. Give \(U\) the lexical
and binary productions of every such \(V\), then delete the unit
productions. Every finite unary chain leading to a lexical or
binary step can be contracted in this way, and each new production
can be expanded along a witnessing chain. Cycles cause no difficulty.

Tabulate the nonterminals deriving each nonempty interval of the
word in order of increasing length. There are \(O(n^2)\) intervals,
each with at most \(n-1\) splits. The numbers of nonterminals and
binary productions are fixed.
\end{proof}

The cost of constructing \(\CFG\) depends on the grammar. In
particular, the enumeration of \(T_m(P)\) is part of preprocessing.
Theorem~\ref{thm:NP} concerns a different input, a sequent whose
types can grow with the instance.

\section{Conclusion}\label{sec:conclusion}

For the assumption \(p,q\seq p\), closing the initial sequents
under cut produces \(p,q^j\seq p\) for all \(j\geq1\). A grammar
needs only the binary production \(\nt p\to\nt p\nt q\) to account
for these iterations. The question was whether an equally finite
description survives the interaction with the Lambek rules.

Lemma~\ref{lem:flat} supplies the essential bound. Two adjacent types
can be replaced by one whose size stays within the same odd bound,
however often an assumption has been used. In the calculus with
brackets, Lemma~\ref{lem:bracket} removes a chosen pair of brackets
within that bound. The set of nonterminals can therefore be fixed
before the input word is known. For derivability, the same atomic
rules admit a different estimate. Equation~\eqref{eq:count} bounds
the number of binary atomic steps by the atom count of the sequent,
and repeated unary steps can be shortened.

\clearpage
\appendix
\section{Odd powers of the proof graphs}\label{app:graph}

For completeness we prove the graph fact used in
Lemma~\ref{lem:flat} directly for the graphs of
Lemma~\ref{lem:distance}. The general theorem for chordal graphs is
due to Balakrishnan and Paulraja \cite{BalakrishnanPaulraja1983}.

\begin{lemma}\label{lem:powers}
If \(G\) is a graph constructed in Lemma~\ref{lem:distance}, then
\(G^{2k+1}\) is chordal for every integer \(k\geq0\).
\end{lemma}
\begin{proof}
We first arrange cliques of \(G\) as the bags of a tree. Each vertex
belongs to a bag, each edge has both ends in some bag, and the bags
containing any specified vertex form a connected subtree. For the
identity graph take its edge as the sole bag. For a gluing at one
vertex, join the two trees by an edge between bags containing that
vertex. This also handles the attachment of a leaf. For the
\(\hyptwo\) step add a bag \(\{x,z,y\}\) and join it to a bag
containing \(x,z\) in the first tree and a bag containing \(z,y\)
in the second. Such bags exist because \(xz\) and \(zy\) are edges.
This maintains the connectedness condition, including for \(z\).
Erasing marks has no effect on the bags.

For a vertex \(v\) of \(G\) let \(T_v\) be the set of tree nodes whose bags
meet the ball of radius \(k\) about \(v\). It is a subtree. The ball
is connected, the bags for any one vertex are connected, and the
two subtrees for adjacent vertices meet in a bag containing their edge.
Now
\[
        T_u\cap T_v\ne\varnothing
          \quad\Longleftrightarrow\quad d_G(u,v)\leq 2k+1.
\]
A common bag contains a vertex of each ball. These vertices coincide
or are adjacent, since the bag is a clique. Conversely, along a
shortest path of length at most \(2k+1\) the two balls share a vertex
or contain the two ends of an edge between them. In either case
some bag meets both balls.

It remains to see why the intersection graph of these subtrees is
chordal. Root the tree of bags. In a nonempty subtree there is a
unique node closest to the root. It lies on the path from the root
to every node of that subtree. On a simple cycle of length at least
four in the intersection graph, choose a subtree whose closest node
\(w\) is as deep as possible. Each of its two neighbors on the cycle
meets the chosen subtree. On the root path to such a meeting point
the closest node of the neighbor is at or above \(w\). Connectedness
therefore puts \(w\) in both neighboring subtrees. They meet, giving
a chord of the cycle.
\end{proof}

\end{document}